\documentclass[sigconf,nonacm]{acmart}
\AtBeginEnvironment{table}{}
\AtBeginEnvironment{table*}{}
\usepackage{algorithm}
\usepackage{xurl}
\setcopyright{none}
\renewcommand\footnotetextcopyrightpermission[1]{}
\acmDOI{}
\acmISBN{}
\makeatletter
\renewcommand{\@mkauthors}{%
  \global\setbox\mktitle@bx=\vbox{\unvbox\mktitle@bx
    \hsize=\textwidth\centering\medskip
    \preprintauthors\par\bigskip}}
\makeatother
\begin{document}
\title[Duet-SpMM]{Duet-SpMM: Co-Designing Sparse Formats and Hierarchical Workload Partitioning for NPUs}
\author{Shuaixin Zhu}
\author{Guotong Guo}
\author{Meng Hao}
\email{haomeng@hit.edu.cn}
\author{Hao Chen}
\author{Jiaming Wu}
\author{Hanbo Zhang}
\author{Weizhe Zhang}
\email{wzzhang@hit.edu.cn}
\author{Hui He}
\author{Hongwei Yang}
\author{Jiu Lou}
\affiliation{\institution{Harbin Institute of Technology}\city{Harbin}\state{Heilongjiang}\country{China}}
\renewcommand{\shortauthors}{Zhu et al.}
\newcommand{\preprintauthors}{%
  {\large Shuaixin~Zhu\quad Guotong~Guo\quad Meng~Hao\textsuperscript{*}\quad Hao~Chen\quad Jiaming~Wu\par}
  {\large Hanbo~Zhang\quad Weizhe~Zhang\textsuperscript{*}\quad Hui~He\quad Hongwei~Yang\quad Jiu~Lou\par}
  \smallskip
  Harbin Institute of Technology, Harbin, Heilongjiang, China\par
  {\small \textsuperscript{*}Corresponding authors: \href{mailto:haomeng@hit.edu.cn}{haomeng@hit.edu.cn}, \href{mailto:wzzhang@hit.edu.cn}{wzzhang@hit.edu.cn}\par}}
\begin{abstract}
Sparse–dense matrix multiplication (SpMM) is a fundamental kernel in graph neural networks and scientific computing. Modern NPUs feature physically decoupled matrix and vector engines, offering opportunities for concurrent SpMM execution. However, the irregularity of sparse workloads, coupled with the distinct computational granularities and data movement patterns of the two engines, makes it challenging to accurately estimate execution costs and balance workloads across and within engines. We present Duet-SpMM, a framework that co-designs sparse storage formats and hierarchical workload partitioning for dual-engine NPUs. At its core is a multi-granularity cost model that captures the interplay between sparse data organization and hardware execution paths. Our key insight is that partitioning itself can introduce additional execution costs, potentially altering the workload distribution predicted before partitioning. Building on this insight, we develop a hierarchical partitioning strategy that exploits the relative execution advantages of heterogeneous engines and explicitly accounts for the additional costs incurred when distributing tasks across physical cores. We further introduce a three-stage adaptive reordering strategy that balances preprocessing overhead against potential execution gains. We evaluate Duet-SpMM on 636 sparse matrices on the Atlas 800I A2 with Ascend NPUs. Using only matrices for which both Duet-SpMM and the respective baseline completed execution, we obtain geometric mean speedups of $3.91\times$, $2.99\times$, and $1.93\times$ over three recent state-of-the-art NPU SpMM methods (NeutronSparse, AscSpMM, and Ascend-SpMM, respectively). Including one-time costs, we estimate geometric mean end-to-end speedups of $1.31\times$ over PyG and $2.28\times$ over MindSpore-GL for GCN training.

\end{abstract}
\maketitle
\raggedbottom
\section{Introduction}\label{sec:1}

Sparse–dense matrix multiplication (SpMM) is a fundamental operation in linear algebra~\cite{ref43}. It computes $C=A\times B$, where A is sparse and B is dense. The rapid growth of sparse data in machine learning, scientific computing, and other fields~\cite{ref44,ref45,ref46} has made SpMM a key computational primitive. In graph neural networks~\cite{ref13,ref47}, for example, the adjacency matrices of real-world graphs are typically highly sparse, and aggregating features from neighboring nodes can be expressed as SpMM. In scientific computing~\cite{ref48,ref49}, widely used iterative solvers such as CG and GMRES~\cite{ref50} also rely heavily on SpMM in their core iterations. SpMM performance is therefore critical to these applications.

SpMM faces two major performance challenges on parallel platforms. First, SpMM is memory-bandwidth bound. Its low arithmetic intensity and the irregular distribution of nonzeros make it difficult to use the available bandwidth efficiently. Prior work addresses this challenge through storage formats and preprocessing techniques that improve memory locality~\cite{ref12,ref51,ref52} or through pipelining that hides data transfer latency~\cite{ref14,ref16}. HR-SpMM~\cite{ref18}, for example, partitions the matrix by row length, assigning long rows to Tensor Cores and short rows to individual warps. Jigsaw~\cite{ref53} combines column reordering at multiple granularities with a multilevel storage format to organize unstructured sparsity into regular blocks suited to Sparse Tensor Cores. Second, an irregular distribution of nonzeros can leave some execution units with far more work than others. The resulting load imbalance is another major source of performance loss. A common remedy is to use the sparsity pattern to guide finer-grained task assignment~\cite{ref54,ref55}.

As demand for AI computation grows, more accelerators are being built around dedicated matrix engines. Representative designs include Google TPUs~\cite{ref01,ref02}, Cambricon MLUs~\cite{ref03,ref04}, and Huawei Ascend NPUs~\cite{ref05,ref25}. Compared with GPUs, NPUs typically have more specialized compute and memory architectures. Separate units handle matrix and vector operations. Matrix units generally perform multiply–accumulate operations at a fixed, coarse granularity and impose strict requirements on operand shapes and data layouts. NPUs also typically expose a hierarchy of software-managed on-chip buffers. Moving data between levels requires explicit DMA instructions subject to alignment and transfer granularity constraints. GPU SpMM optimizations often rely on thread-level parallelism and flexible task scheduling, making them difficult to port directly to NPUs.

In this work, we focus on optimizing SpMM for Ascend NPUs. Ascend NPUs use AI Cube cores (AICs) for matrix operations and AI Vector cores (AIVs) for vector operations. Where nonzeros cluster together, AICs can exploit the high throughput of block matrix multiplication. Where nonzeros are scattered, AIVs can process them individually, avoiding redundant computation on padding zeros. Both patterns often occur within a single sparse matrix. Assigning each region to the engine best suited to its sparsity pattern allows the two engines to execute the same SpMM operation concurrently.

Prior work coordinates the two engines in different ways. AscSpMM~\cite{ref10} uses AIVs to gather and rearrange dense operands, pipelining this preparation with matrix multiplication on AICs. Other methods exploit both the matrix capabilities of AICs and the vector capabilities of AIVs by assigning different regions of the sparse matrix to the two engines for concurrent SpMM. Performance then depends on how the work is divided. To guide this decision, these methods use cost models to estimate the execution time of a sparse workload on each engine. NeutronSparse~\cite{ref07} combines measured compute throughput with the arithmetic work required by the sparse matrix to determine an initial partition. It then migrates tasks dynamically based on execution feedback from earlier iterations. Ascend-SpMM~\cite{ref09} takes a bandwidth-based approach. It uses the sparsity pattern to estimate how much data each execution path reads from the dense matrix B and combines these estimates with the effective memory bandwidth of each engine.

The actual cost of SpMM, however, also depends on how the sparse matrix is stored and how each execution path moves and processes the data. Even workloads with similar nonzero counts can differ substantially in how often they transfer matrix blocks, process row windows, and write back results. Arithmetic work or data volume alone can be a poor predictor of these costs. Moreover, even when a model predicts that both engines will finish at the same time, uneven workloads across physical cores within either engine can still limit overall performance.

To increase block fill ratios, prior work groups rows whose nonzeros occupy similar column positions~\cite{ref07,ref29}. This reduces both redundant computation and data movement due to zero padding. The payoff from reordering, however, varies across matrices. For a matrix that already has a well-defined block structure, an elaborate reordering algorithm may incur substantial preprocessing overhead for little performance gain.

\textbf{Our work.} These observations motivate Duet-SpMM, a format-aware approach to SpMM that coordinates the matrix and vector engines on Ascend NPUs. To accommodate the engines’ different computational granularities and data transfer paths, we organize the input to AICs in Duet-BCSR, a new hierarchical block format. For AIVs, we use WCSR, a variant of the CSR format that preserves row-window information.

We build a cost model that captures how each format is processed along its execution path. The model explicitly accounts for the costs of processing matrix blocks, individual nonzeros, and row windows. We first estimate the cost of each row window on both engines and use a greedy migration strategy to partition the windows between them. Within each engine, we then use the estimated costs to divide the work among physical cores at the granularity of blocks on AICs or individual nonzeros on AIVs. The goal is to bring the predicted completion times of the cores as close together as possible.

To balance the benefits of reordering against preprocessing overhead, we also design a three-stage adaptive strategy that uses the sparsity pattern and the outcome of a lightweight reordering step to decide whether further reordering is worthwhile. Our kernels use pipelining to overlap data transfers with computation. We also explore an interleaved layout that pairs row windows containing few blocks.

We make the following contributions.

\begin{itemize}

\item We present Duet-SpMM, a format-aware SpMM framework that coordinates matrix and vector execution on Ascend NPUs. Drawing on the sparse storage formats and the execution paths of AICs and AIVs, we develop a multi-granularity cost model that explicitly captures the execution costs of processing matrix blocks, individual nonzeros, and row windows. Our split-aware hierarchical partitioning uses this model to assign windows to engines and accounts for the fixed cost of each resulting segment when splitting a window across cores.

\item We design two sparse storage formats, Duet-BCSR and WCSR, tailored to the matrix and vector engines, respectively. Hierarchical data organization and explicit indices reduce the runtime overhead of data transfers and index processing while supporting task assignment and workload partitioning.

\item We devise a simple three-stage heuristic that adaptively selects a reordering algorithm for each sparse matrix. The selection process adds little overhead and avoids the expense of applying a costly reordering algorithm to every matrix.

\item We evaluate Duet-SpMM on 636 sparse matrices on the Atlas 800I A2. Using only matrices for which both Duet-SpMM and the respective baseline completed execution, we obtain geometric mean speedups of $7.12\times$, $3.91\times$, $2.99\times$, and $1.93\times$ over Moustafa, NeutronSparse, AscSpMM, and Ascend-SpMM, respectively. It outperforms both NeutronSparse and Ascend-SpMM on 91.04\% of the matrices. We also conduct a cross-platform comparison with GPU methods that use similar approaches. Including one-time costs, we estimate geometric mean end-to-end speedups of $1.31\times$ over PyG and $2.28\times$ over MindSpore-GL for GCN training.

\end{itemize}

\section{Background and Motivation}\label{sec:2}

\subsection{Background}\label{sec:2.1}

\begin{figure}[t]
\centering
\includegraphics[width=\linewidth]{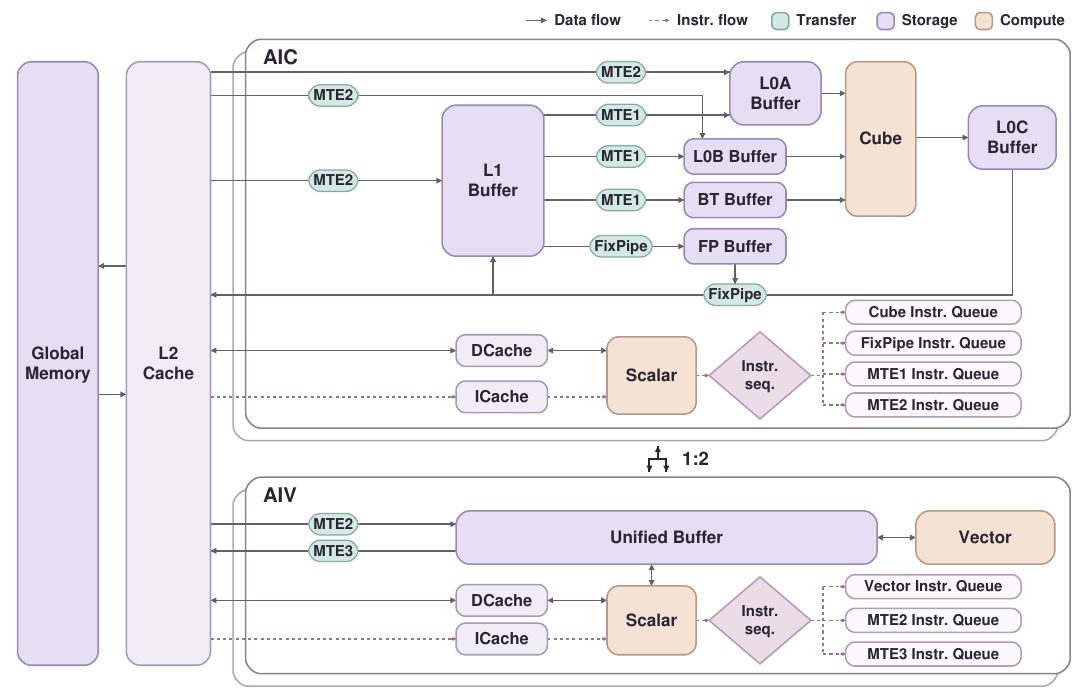}
\caption{NPU architecture on the Atlas 800I A2 platform.}
\label{fig:architecture}
\Description{NPU architecture on the Atlas 800I A2 platform.}
\end{figure}

\subsubsection{NPU Architecture of the Atlas 800I A2}

The Ascend processor in the Atlas 800I A2 server is a domain-specific NPU for deep learning training and inference. It uses the Da Vinci architecture~\cite{ref05,ref25}, illustrated in Figure~\ref{fig:architecture}. Whereas a GPU relies on hardware warp schedulers to dispatch work across homogeneous compute units, Ascend physically separates compute resources into two types of cores. Each group contains one AI Cube core (AIC) for matrix multiplication and two AI Vector cores (AIVs) for vector operations. Each core has its own compute units, on-chip buffers, and memory transfer engines. The cores share an on-chip L2 cache and off-chip HBM.

The NPU has three types of execution units. The Scalar Unit processes scalar data, controls program flow, and issues all instructions from a single thread. The Cube Unit executes matrix multiply–accumulate operations using the MMAD instruction. It supports FP16 and FP32 inputs and loads operands in $16\times 16$ tiles called fractals. The Vector Unit performs SIMD arithmetic and is well suited to fine-grained, irregular operations on individual elements.

Software explicitly manages a deep memory hierarchy. On an AIC, data enters the chip from off-chip global memory (GM) via MTE2. The L1 buffer stages matrix blocks for computation. The L0A and L0B buffers hold the left and right operands of the Cube Unit in fractal layout~\cite{ref26}, and L0C accumulates partial products from MMAD. On an AIV, the unified buffer (UB) holds gathered data and operands for vector operations. Dedicated memory transfer engines (MTEs) move data between levels. MTE1 handles on-chip transfers between L1 and the L0A, L0B, and L0C buffers, as well as between L1 and the UB. MTE2 transfers data from GM to L1 or the UB, and MTE3 moves data from the UB to GM or L1. Cube results leave L0C through FixPipe.

Ascend hides latency through explicit instruction pipelining. A single thread on the Scalar Unit issues compute and transfer instructions to independent hardware queues for the Scalar, Cube, Vector, MTE1, MTE2, and MTE3 units. Instructions execute in FIFO order within a queue, while different queues can advance concurrently. Programmers explicitly enforce dependencies across queues using synchronization primitives such as \texttt{set\_flag} and \texttt{wait\_flag}. In this single-issuer, multi-queue model, hardware does not automatically reorder or schedule the instruction stream. Performance therefore depends on how carefully software interleaves transfers and computation. Poor scheduling can starve individual engines of requests, wasting both memory bandwidth and compute capacity.

\subsubsection{Execution Paths for SpMM}

SpMM computes $C=A\times B$, where A is an $M\times K$ sparse matrix, B is a $K\times N$ dense matrix, and C is the $M\times N$ dense output matrix. SpMM is a key kernel in graph neural networks, recommender systems, and scientific computing. The sparsity pattern of A determines which operations are performed and leads to irregular memory accesses, making SpMM typically memory-bound. The decoupled architecture of Ascend NPUs offers two execution paths, one on AICs and the other on AIVs.

\paragraph{The Cube Path}

\begin{figure}[t]
\centering
\includegraphics[width=\linewidth]{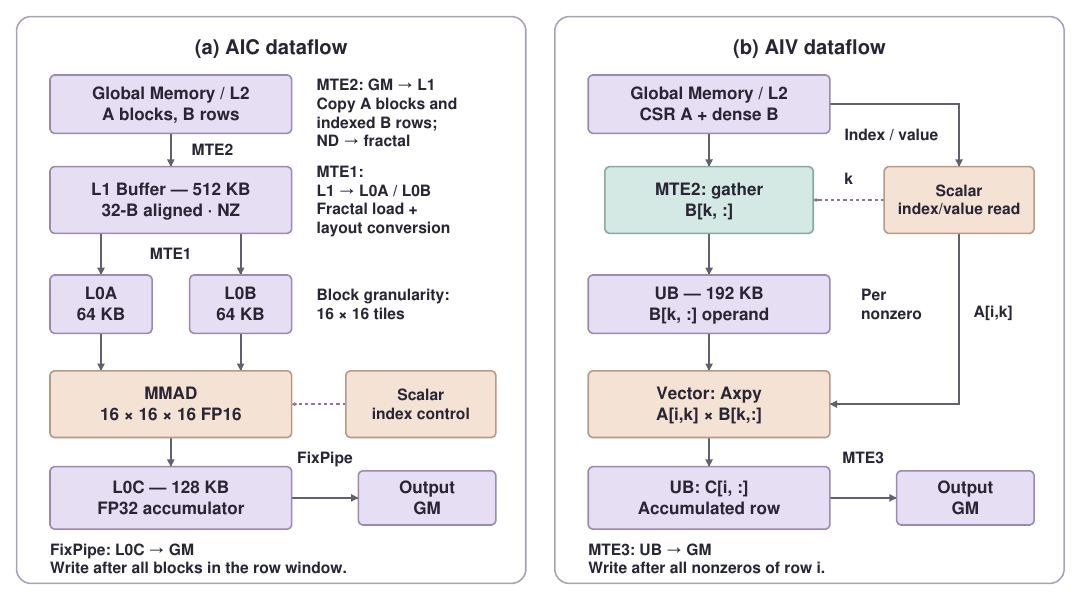}
\caption{Data movement and computation for SpMM on AICs and AIVs.}
\label{fig:dataflow}
\Description{Data movement and computation for SpMM on AICs and AIVs.}
\end{figure}

As Figure~\ref{fig:dataflow}(a) shows, the Cube path follows an approach used by sparse kernels on GPU Tensor Cores~\cite{ref13}. It first converts the sparse matrix into fixed-size dense blocks. Within each row window, it compacts column segments containing nonzeros and pads them with zeros to form $16\times 16$ blocks that serve as the left operands of the Cube Unit. 

At runtime, each block moves through the memory hierarchy. CopyInA transfers blocks of A from GM to L1 via MTE2. CopyInB uses the block’s column indices to fetch the corresponding rows of B from GM into L1. SplitA and SplitB then use MTE1 to load fractals from L1 into L0A and L0B, transposing them as needed. MMAD performs a $16\times 16\times 16$ matrix multiply–accumulate on the operands in L0A and L0B, accumulating partial products in L0C. Once all blocks in a row window have been processed, the kernel writes the result from L0C to GM through FixPipe. Transferring and processing entire blocks gives this path high throughput, as a single instruction handles a $16\times 16\times 16$ operation. Padding zeros, however, also consume bandwidth and arithmetic operations. In sparse regions with low block fill ratios, they can substantially reduce useful throughput.

\paragraph{The Vector Path}

\begingroup\emergencystretch=4em\relax As Figure~\ref{fig:dataflow}(b) shows, the Vector path accumulates results by row, adapting Gustavson’s row-wise accumulation scheme to SpMM \cite{ref27}. In $C[i,:]=\sum_k A[i,k]\cdot B[k,:]$, each nonzero of A scales an entire row of B, and the product is added to the output row. At runtime, the Scalar Unit and MTE2 first read row pointers and column indices to locate the nonzeros in the current row and identify the corresponding rows of B. The kernel then reads the scalar values of A and uses their column indices to gather rows of B from GM into the UB. The Vector Unit performs Axpy operations to accumulate the scaled vectors in an output buffer in the UB. MTE3 writes each completed row back to GM. This element-wise path requires no zero padding. Both the arithmetic work and the volume of data read from B scale with the number of nonzeros, and the gathered rows lend themselves to SIMD multiply–accumulate operations. However, per-element index calculations and bookkeeping put pressure on the single thread issuing instructions on the Scalar Unit. Each gather also moves just one row of N elements, considerably less data than a full block transfer on the Cube path, reducing efficiency per instruction.\par\endgroup

These complementary strengths motivate partitioning work across the two engines. The Cube path offers high throughput in row windows where nonzeros cluster into well-filled blocks. In regions with scattered nonzeros and low block fill ratios, the Vector path saves work by avoiding padding. To exploit the full capacity of this decoupled architecture, we need to quantify how well each engine handles different sparsity patterns and use these estimates to partition work between AICs and AIVs. Section~\ref{sec:3} describes our cost-model-based solution.
\begin{figure}[t]
\centering
\includegraphics[width=\linewidth]{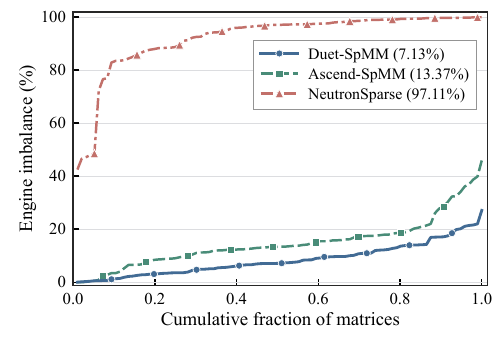}
\caption{Engine imbalance across 96 medium-sized and large sparse matrices. Matrices are ranked independently for each method in ascending order of imbalance. The horizontal axis shows the cumulative fraction of matrices.}
\label{fig:imbalance}
\Description{Engine imbalance across 96 medium-sized and large sparse matrices. Matrices are ranked independently for each method in ascending order of imbalance. The horizontal axis shows the cumulative fraction of matrices.}
\end{figure}

\begin{figure}[t]
\centering
\includegraphics[width=\linewidth]{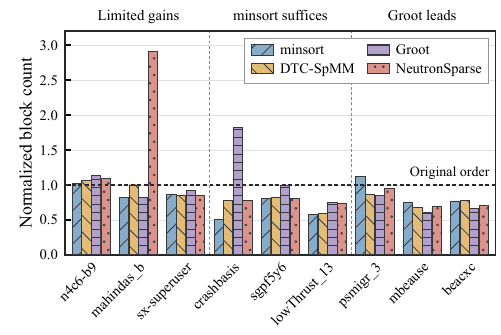}
\caption{Representative results of row reordering.}
\label{fig:reordering}
\Description{Representative results of row reordering.}
\end{figure}

\subsection{Motivation}\label{sec:2.2}
\begin{figure*}[!t]
\centering
\includegraphics[width=.92\linewidth]{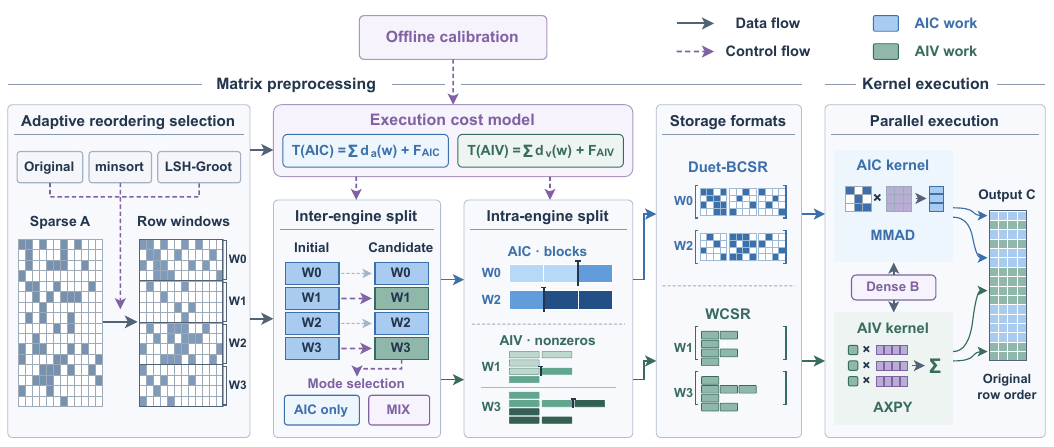}
\caption{Overview of Duet-SpMM.}
\label{fig:overview}
\Description{Overview of Duet-SpMM.}
\end{figure*}

\subsubsection{Balancing Work Across Engines}

AICs and AIVs favor different sparsity patterns. A central challenge in partitioning SpMM is to have the two engines finish at nearly the same time. Prior work such as HotTiles~\cite{ref28} uses analytical models to assign workloads of different densities to heterogeneous processing units. On Ascend NPUs, NeutronSparse~\cite{ref07} models execution time using arithmetic work and measured effective throughput. It estimates work from the volume of block computation on one engine and the nonzero count on the other, then refines the initial partition through online task migration. Ascend-SpMM~\cite{ref09} models the cost of accessing the dense matrix B. It uses the number of nonempty column segments and the nonzero count in a row window to estimate data traffic on the two paths and predicts execution time from their effective bandwidths. These studies establish the importance of both effective hardware throughput and sparsity patterns. 

Models based primarily on data volume may overlook how often a kernel initializes a window, processes a partially filled block, or writes back results. For example, the same number of nonzeros or active column segments can require more initialization, index processing, and writebacks when spread across many windows than when concentrated in a few. Folding these operations into throughput or bandwidth coefficients obscures how their costs vary with the number of windows and the way they are split. This distinction warrants particular attention for windows with few blocks or nonzeros, small workloads, and windows shared by multiple cores.

Estimating execution time from total work and core count also implicitly assumes that work is evenly distributed among physical cores. If a single core receives several windows with many blocks or nonzeros, the last core to finish can determine the runtime of the entire kernel even when average loads on the two engines are comparable. Splitting such a window can reduce idle time, but each participating core must then initialize its own window segment and write back partial results. Task assignment must therefore account for both the cost of a window on each path and how it will be split within the chosen engine.

These observations lead us to develop a more detailed cost model that accounts for sparse storage formats and hardware data transfer paths (Section~\ref{sec:3.3}). We use it to balance work both across and within engines. To examine how cost models affect the initial partition, we compare the engine imbalance of three methods. As Figure~\ref{fig:imbalance} shows, median imbalance is \textcolor{black}{7.13}\% for Duet-SpMM, \textcolor{black}{13.37}\% for Ascend-SpMM, and \textcolor{black}{97.11}\% for our reimplementation of NeutronSparse. The NeutronSparse result measures the initial partition before the first migration between epochs. NeutronSparse relies primarily on dynamic task migration in subsequent epochs to correct imbalance, so its benefits depend on later SpMM calls reusing the partition. By explicitly modeling the execution costs associated with each format, Duet-SpMM obtains a relatively balanced initial partition during preprocessing.

\subsubsection{The Cost–Benefit Trade-off in Reordering}

Many recent SpMM optimizations target matrix engines such as NVIDIA Tensor Cores and the Cube Unit on Ascend NPUs. These engines multiply entire blocks, so the density of nonzeros within the blocks determines how much computation and data movement a matrix requires. A common approach reorders rows by similarity, grouping rows with nonzeros in similar positions so that more empty blocks can be skipped. When both engines run concurrently, changing the row order can also alter the overlap among active columns within each window, affecting the number of blocks after column condensation and the relative execution costs of the two engines. Two problems remain. No single reordering method works well for every sparsity pattern, and improvements in SpMM performance often come at the cost of longer preprocessing. 

We evaluated reordering methods from prior work on our test set and counted the nonempty blocks produced by each method. Figure~\ref{fig:reordering} shows representative results. All four methods increase the block count for n4c6-b9. For crashbasis, even the lightweight minsort algorithm cuts the block count by roughly half. For mbeause, the more elaborate Groot algorithm reduces it further. The methods vary both in cost and in the matrices for which they are effective. Selecting a method based on the sparsity pattern could therefore balance preprocessing latency against execution performance, provided that the selection process itself adds little to wall-clock time. To this end, we design a three-stage adaptive heuristic that seeks to retain the benefits of reordering while minimizing preprocessing overhead.

\begin{figure*}[t]
\centering
\includegraphics[width=.80\textwidth]{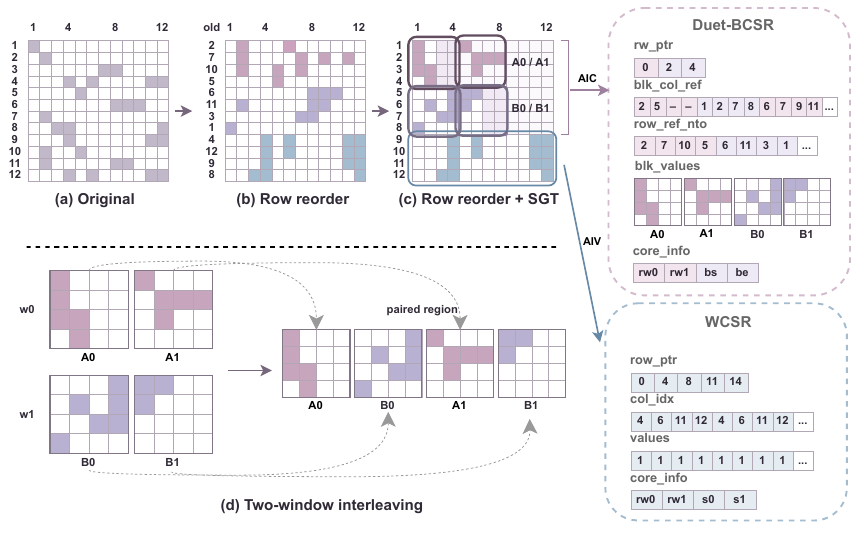}
\caption{Duet-BCSR and WCSR storage formats.}
\label{fig:formats}
\Description{Duet-BCSR and WCSR storage formats.}
\end{figure*}

\section{Duet-SpMM}\label{sec:3}

\subsection{Overview}\label{sec:3.1}

Figure~\ref{fig:overview} outlines the workflow of Duet-SpMM. We first calibrate cost models offline for the AIC and AIV execution paths, taking into account the sparse storage formats and hardware architecture. For each new sparse matrix, a three-stage adaptive strategy uses the original sparsity pattern and the outcome of lightweight reordering to choose among retaining the original order, applying minsort, and performing a more detailed search with LSH-Groot. Once the row order is fixed, we group consecutive rows into windows. For each window, we count the nonzeros and the blocks that remain after column condensation and use these counts to estimate its execution cost on each engine.

We initially assign all windows to AICs and use the cost model to select windows for migration to AIVs. We stop when further migration no longer reduces the predicted completion time of the slower engine. We then compare this candidate partition with the AIC-only plan. We enable concurrent execution (MIX) only if the predicted AIC-only runtime exceeds a time threshold and the expected savings justify the extra launch and synchronization costs. Otherwise, we use AIC-only execution. Once the engine assignments are fixed, we store AIC inputs in Duet-BCSR and AIV inputs in WCSR. We use the estimated work per window to partition tasks further by block on AICs and by nonzero on AIVs, aiming to equalize the predicted completion times of the physical cores. At runtime, our kernels use multistage pipelining, rearrangement of interleaved blocks, and coalesced writeback to make efficient use of memory bandwidth and compute resources. The following sections describe each component.

\subsection{Sparse Storage Formats}\label{sec:3.2}

We use row windows as a common unit of task assignment and design separate sparse storage formats for the two engines to accommodate their different computational granularities and data transfer paths.

We store windows assigned to AICs in Duet-BCSR, a hierarchical block format. As Figure~\ref{fig:formats}(a)--(c) shows, we first apply SGT~\cite{ref13} to condense the columns of each window of $\texttt{Block\_M}$ rows, removing columns that contain only zeros within that window. We pack the remaining columns in groups of $\texttt{Block\_K}$ to form $\texttt{Block\_M}\times \texttt{Block\_K}$ blocks, padding the last group with zeros if it contains fewer than $\texttt{Block\_K}$ columns. We set $\texttt{Block\_M}=\texttt{Block\_K}=16$ to match the granularity of the Cube Unit. We store blocks from the same window contiguously so that AICs can transfer them in groups. The array \texttt{rw\_ptr} records the starting block offset of each window, \texttt{blk\_values} stores block values contiguously, and \texttt{blk\_col\_ref} maps condensed columns back to their original indices so that the kernel can fetch the corresponding rows of B. For some short windows, we can also interleave blocks from two adjacent windows.

AIVs operate on individual nonzeros. Using the same block format would require them to process padding zeros or decode additional indices within each block. We therefore extend the row-major layout of CSR with row-window information to obtain WCSR. Each window uses $\texttt{Block\_M}+1$ row pointers (\texttt{row\_ptr}) to delimit the nonzeros of its rows, with adjacent rows sharing a boundary. The kernel locates the nonzeros of a row using two consecutive pointers and reads their column indices and values sequentially from \texttt{col\_idx} and \texttt{values}.

In both formats, \texttt{core\_info} uses four integers per physical core to specify its window range and the split positions within the first and last windows. Offsets count blocks on AICs and nonzeros on AIVs. The array \texttt{row\_ref\_nto} maps new row indices back to their original indices to restore the output row order. These explicit indices require additional storage but let the kernel locate data directly, reducing runtime indexing and control overhead and easing pressure on the Scalar Unit.

Both formats also make it straightforward to quantify the work in each window during preprocessing. If window $w$ contains $u_{w}$ distinct columns with nonzeros, an AIC processes $b_w=\lceil u_w/\texttt{Block\_K}\rceil$ blocks. The number of nonzeros $n_{w}$ processed by an AIV is the difference between the last and first row pointers of the window. Regardless of which engine processes a nonempty window, the kernel must read its indices, initialize an accumulator, and write back the result. When multiple physical cores share a window, each core must handle its own segment. Execution cost thus depends on how many windows there are and how they are split, in addition to the block and nonzero counts.

\subsection{Cost Model}\label{sec:3.3}

Analytical performance models have been used to predict NPU operator latency under different parameter configurations and guide operator optimization~\cite{ref32}. As discussed in Section~\ref{sec:2.2}, balancing work across heterogeneous engines requires accurate cost estimates for different sparse workloads on AICs and AIVs. Using the Duet-BCSR and WCSR formats described above, we classify data transfers, index processing, arithmetic operations, and writebacks by the granularity at which they occur. We then build a separate cost model for each engine.

We formulate the two-engine partitioning problem as follows. The reordered matrix consists of $W$ row windows, with $b_{w}$ nonempty blocks and $n_{w}$ nonzeros in window $w$. Let $\Omega=\{0,1,\ldots,W-1\}$ denote the set of all windows. A partition is specified by a subset $S\subseteq\Omega$ assigned to AIVs, leaving $\Omega\setminus S$ for AICs. Given $P_{\mathrm{AIC}}$ available AICs and $P_{\mathrm{AIV}}$ available AIVs, we estimate the wall-clock times of the two engines as follows.

\begin{equation}\label{eq:aic}
T_{\mathrm{AIC}}(S)=\sum_{w\notin S}d_a(w)+F_{\mathrm{AIC}} ,
\end{equation}
\begin{equation}\label{eq:aiv}
T_{\mathrm{AIV}}(S)=\sum_{w\in S}d_v(w)+F_{\mathrm{AIV}}.
\end{equation}
Here, $F_{\mathrm{AIC}}$ and $F_{\mathrm{AIV}}$ are the mode-specific fixed costs of the two engines. To distinguish nonempty windows from empty ones, we define $\delta_w$ using the number of nonzeros $n_w$ in window $w$.
\begin{equation}\label{eq:nonempty}
\delta_w=\begin{cases}1, & n_w>0,\\0, & n_w=0.\end{cases}
\end{equation}
The marginal contributions of window $w$ to the predicted completion times of the two engines are
\begin{equation}\label{eq:da}
d_a(w)=\frac{a_{\mathrm{blk}}b_w+a_{\mathrm{win}}\delta_w+a_{\mathrm{emp}}(1-\delta_w)}{P_{\mathrm{AIC}}},
\end{equation}
\begin{equation}\label{eq:dv}
d_v(w)=\frac{v_{\mathrm{nnz}}n_w+v_{\mathrm{win}}\delta_w}{P_{\mathrm{AIV}}}.
\end{equation}
The numerators in Equations~\eqref{eq:da} and~\eqref{eq:dv} estimate the cost of processing window $w$ on a single AIC and a single AIV, respectively. Assuming balanced workloads within each engine, we divide these costs by the corresponding core counts to obtain $d_a(w)$ and $d_v(w)$. Because the engines run concurrently, the larger of their predicted times determines when execution completes. The optimal partition therefore satisfies

\begin{equation}\label{eq:objective}
S^*=\underset{S\subseteq\Omega}{\arg\min}\max\{T_{\mathrm{AIC}}(S),T_{\mathrm{AIV}}(S)\}.
\end{equation}

Each coefficient represents a set of operations whose occurrences we can count. On AICs, $a_{\mathrm{blk}}$ captures per-block index accesses, CopyIn operations, and MMAD instructions. The coefficient $a_{\mathrm{win}}$ covers per-window index accesses and the coalesced writeback of a $16\times N$ output block. For an empty window, $a_{\mathrm{emp}}$ accounts for two serial row-pointer reads and a branch. On AIVs, $v_{\mathrm{nnz}}$ covers reading each value of A and its column index, gathering the corresponding row of B via MTE2, and performing Axpy. The coefficient $v_{\mathrm{win}}$ covers row-pointer reads and the writeback of 16 output rows per window. The fixed costs $F_{\mathrm{AIC}}$ and $F_{\mathrm{AIV}}$ include queue initialization, kernel startup, and final-window writeback in MIX mode.

We calibrate the coefficients once offline and keep them fixed at runtime. We select representative matrices spanning the sparsity classes and fit the model to the completion times of the two engines measured separately with msprof.

\begin{figure*}[t]
\centering
\includegraphics[width=\linewidth]{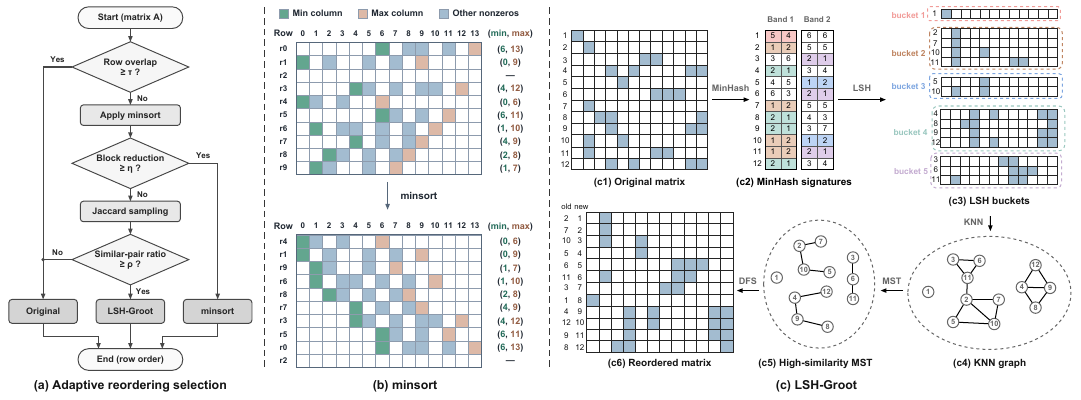}
\caption{Adaptive reordering selection and the two row reordering methods.}
\label{fig:adaptive}
\Description{Adaptive reordering selection and the two row reordering methods.}
\end{figure*}

\subsection{Split-Aware Hierarchical Partitioning}\label{sec:3.4}

Using the cost model in Section~\ref{sec:3.3}, we first partition row windows between the engines to bring their predicted completion times as close together as possible. Even with balanced aggregate loads, a few physical cores assigned particularly heavy windows can delay an entire engine. We therefore partition work more finely within each engine, charging the fixed window overhead to each core that processes a segment of the window.

\textbf{Inter-engine partitioning.} The makespan minimization problem in Section~\ref{sec:3.3} is NP-hard in general. To keep the cost of partitioning low, we use a greedy strategy. Initially, all row windows are assigned to AICs, so $S=\varnothing$. Moving window $w$ from AICs to AIVs reduces the predicted AIC time by $d_a(w)$ and increases the predicted AIV time by $d_v(w)$. AICs incur a scanning cost even for empty windows, whereas our model assigns these windows a cost of $d_v(w)=0$. We therefore assign empty windows to AIVs first when constructing the MIX candidate. For windows with $d_v(w)>0$, we quantify the relative benefit of migration using the benefit-to-cost ratio $r(w)$.

\begin{equation}\label{eq:ratio}
r(w)=\frac{d_a(w)}{d_v(w)}.
\end{equation}

A larger $r(w)$ means that each additional unit of AIV time saves more AIC time. Among windows with similar nonzero counts, less overlap in the active columns of different rows generally leaves more blocks after column condensation and thus yields a larger $r(w)$. We sort nonempty windows in descending order of $r(w)$ and consider moving them one at a time, updating both predicted completion times after each move. As migration proceeds, $T_{\mathrm{AIC}}$ is nonincreasing and $T_{\mathrm{AIV}}$ is nondecreasing. We stop when the larger of the two times first fails to decrease and retain the set $\hat S$ that minimized it before that point. This gives the best prefix $\hat S$ of the migration order, which need not be the global optimum $S^*$. One sort and one linear scan suffice, giving a time complexity of $O(W \log W)$.

\textbf{Mode selection.} Even when migration reduces the predicted completion time in MIX mode, the overhead of activating both engines can outweigh the savings, especially for small matrices. The fixed AIC cost differs between modes, so we denote the predicted AIC-only time separately by $T_{\mathrm{only}}$ and the predicted time of the candidate partition by $T_{\mathrm{mix}}(\hat S)=\max(T_{\mathrm{AIC}}(\hat S),T_{\mathrm{AIV}}(\hat S))$. We enable MIX only if $\hat S\ne\varnothing$, $T_{\mathrm{only}}>T_{\min}$, and $T_{\mathrm{mix}}(\hat S)<T_{\mathrm{only}}-H$. Otherwise, we use AIC-only execution. Here, $T_{\mathrm{min}}$ is the threshold for the predicted AIC-only runtime, and $H$ denotes the minimum predicted time savings required to justify dual-engine launch and synchronization overhead.

\textbf{Intra-engine load balancing.} Within an engine, two cores assigned equal numbers of blocks or nonzeros may incur different fixed costs if one processes more windows. When multiple cores share a window, each incurs the fixed cost of its own segment. Following the distinction between computation and window overhead in Section~\ref{sec:3.3}, we express the loads of a nonempty segment $s$ on AICs and AIVs as $L_a(s)=b_s+\lambda_a$ and $L_v(s)=n_s+\lambda_v$, respectively. Here, $b_{s}$ and $n_{s}$ count the blocks and nonzeros in the segment, while $\lambda_a$ and $\lambda_v$ express the fixed cost per segment in equivalent blocks and nonzeros. 

We assign contiguous ranges in storage order so that each core needs only four integers from \texttt{core\_info} to locate its work. For core $c$, we compute a quota from the remaining load $L_{\mathrm{rem}}$ and the number of remaining cores $P_{\mathrm{rem}}$, giving $Q_c=\lceil L_{\mathrm{rem}}/P_{\mathrm{rem}}\rceil$. We assign windows in order and keep them intact whenever possible. When a split is necessary, we split at a block boundary on AICs or a nonzero boundary on AIVs and charge the fixed cost of the remaining segment again when computing the next quota. In regions where blocks from paired windows are interleaved, we restrict splits to even offsets so that each core receives complete pairs.

\subsection{Adaptive Reordering Selection}\label{sec:3.5}

As discussed in Section~\ref{sec:2.2}, grouping similar rows can increase the overlap of active columns within a window and reduce the number of blocks after column condensation. The benefit varies widely across matrices, however, and more sophisticated reordering methods incur additional preprocessing costs. Our three-stage algorithm uses the original sparsity pattern and the outcome of lightweight reordering to choose among retaining the original order, applying minsort, and running LSH-Groot, our extension of Groot~\cite{ref29}. Figure~\ref{fig:adaptive}(a) illustrates the selection process.

\textbf{Step 1. Decide whether to retain the original order.} When adjacent rows already overlap substantially in their active columns, many rows in a window are likely to share columns, leaving little room for improvement. We measure locality in the original order using an adjacent-row overlap score (\texttt{row\_\allowbreak shake\_\allowbreak score}). For each consecutive pair, we compute the fraction of active columns in the first row that are also active in the second. An empty first row gives a score of zero. We average the scores over all adjacent pairs and retain the original order if the mean reaches the threshold $\tau$ ($\tau$ = 0.6).

\textbf{Step 2. Assess the benefit of lightweight reordering.} For matrices with low adjacent-row overlap, we first apply minsort. It sorts nonempty rows lexicographically by their smallest and largest nonzero column indices and places empty rows last. In Figure~\ref{fig:adaptive}(b), for example, rows r4 and r1 both start at column 0, but their last nonzeros occur in columns 6 and 9, respectively. Thus r4 precedes r1. Sorting takes $O(\mathrm{nnz} + M \log M)$ time. We then estimate the total block count after column condensation under both the original and minsort orders. If minsort reduces the count by at least $\eta$ ($\eta$ = 5\%) relative to the original order, we adopt it and skip the subsequent similarity search.

\textbf{Step 3. Decide whether to apply LSH-Groot.} Because minsort considers only the two endpoints of each row, it can miss overlap among the intervening columns. If the first two steps leave the order undecided, we sample row pairs to test whether the matrix contains enough similar rows. Each trial selects a column uniformly among those with at least two nonzeros and randomly draws two rows with nonzeros in that column. We make at most $T$ draws ($T=1024$), discard pairs with identical row indices, and compute the Jaccard similarity of each remaining pair. We consider a pair similar if its similarity is at least $\theta$ ($\theta$ = 0.2). If the fraction of similar pairs among valid samples falls below $\rho$ ($\rho$ = 0.5\%), we retain the original order. Otherwise, we apply LSH-Groot.

\begin{figure*}[t]
\centering
\includegraphics[width=\textwidth]{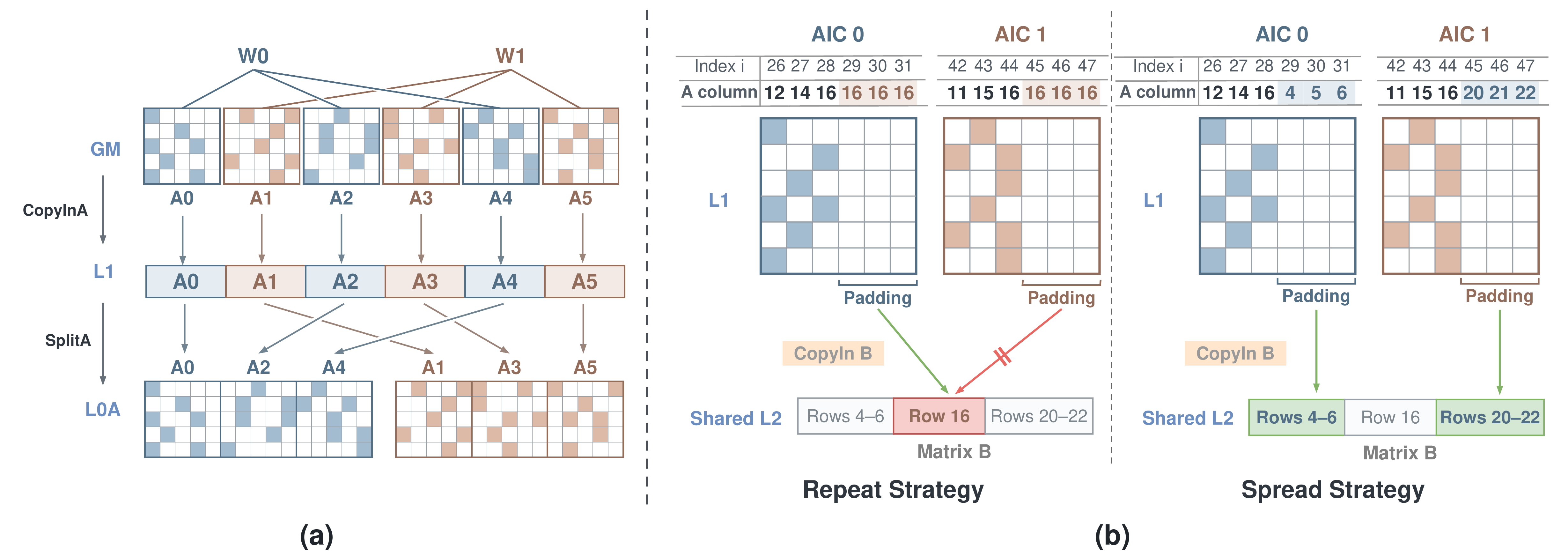}
\caption{Paired-window interleaving and padding in the AIC kernel. (a) CopyInA loads interleaved blocks in one transfer, and SplitA separates them by window. (b) Accesses to $B$ under repeat and spread padding for $K=25$.}
\Description{Window W0 contains A0, A2, and A4. Window W1 contains A1, A3, and A5. Repeated padding directs both cores to row 16 of B. Spread padding directs them to rows 4 through 6 and 20 through 22, respectively.}
\label{fig:aic-kernel}
\end{figure*}

Groot compares rows pairwise to build a nearest-neighbor graph. To reduce the cost of these comparisons, we construct a $P$-dimensional MinHash~\cite{ref34} signature ($P=128$) for the set of active columns in each nonempty row and use locality-sensitive hashing (LSH)~\cite{ref33} to identify candidate pairs. We select $b$ groups of components from each signature. Each group, or band, contains $r$ signature values. Two rows form a candidate pair if all values match in at least one corresponding band. In Figure~\ref{fig:adaptive}(c1)--(c3), row 10 matches row 2 in the first band and row 5 in the second, placing it in both bucket 2 and bucket 3.

A single banding configuration rarely suits all matrices. Fewer values per band make matches more likely and typically produce more candidate pairs. Even with the same number of pairs, exact comparison costs more when long rows occur frequently. We therefore count all candidate pairs generated across bands, remove duplicates, and sum the nonzero counts of both rows in each unique pair to estimate the work of exact comparisons. If either measure exceeds its budget, we increase $r$ and adjust $b$ to make matching more selective. The configuration $(b,r)$ starts at $(28,2)$ and advances to $(42,3)$ and then $(32,4)$ as needed. We compute exact Jaccard similarities only for the surviving candidates. Finally, we follow Groot in building a KNN graph, constructing an MST, and performing DFS to obtain the row order (Figure~\ref{fig:adaptive}(c4)--(c6)).

\textbf{Time complexity.} Let $M$ be the number of rows, $\mathrm{nnz}$ the number of nonzeros, and $\bar d$ the average number of nonzeros per row. Let $P$ denote the signature dimension, $b$ the number of bands, and $C$ the number of distinct candidate pairs. For a rough estimate, we approximate the lengths of candidate rows by the matrix-wide mean. MinHash sketching costs $O((\mathrm{nnz}+M)P)$, and banding, sorting, and grouping cost $O(b\cdot M \log M)$. Exact Jaccard comparisons examine approximately $2C\cdot\bar d$ elements. KNN graph construction, MST construction, and DFS cost $O(C+M)$, $O(C \log M)$, and $O(M)$, respectively. We thus estimate the main reordering cost as $O((\mathrm{nnz}+M)P+bM\log M+C\bar d)$. On sparse graphs, LSH filtering keeps $C$ well below $M^2$, avoiding the $O(K\cdot M^2\cdot \bar d)$ pairwise comparison bottleneck of the original Groot algorithm. 

Selection itself also has modest overhead. Computing \texttt{row\_\allowbreak shake\_\allowbreak score} costs $O(\mathrm{nnz})$, the Jaccard probe costs $O(T\cdot \bar d)$, and minsort costs $O(\mathrm{nnz})$ + $O(M \log M)$. Both block-count simulations take time linear in the number of blocks. Preprocessing is a one-time expense. Subsequent SpMM calls reuse the row permutation, Duet-BCSR and WCSR representations, and per-core task indices. GCN training and iterative solvers can amortize preprocessing over repeated SpMM calls on the same matrix. Section~\ref{sec:4.6} evaluates this trade-off for GCN training.

\subsection{Kernel Implementation}\label{sec:3.6}
As shown in Algorithms~\ref{alg:aic} and~\ref{alg:aiv}, each core reads its assigned row windows and task interval from \texttt{core\_info}. AICs partition work by block and AIVs by nonzero. When multiple cores share a window, they use atomic addition to combine their partial results in the same output window.

\subsubsection{AIC Kernel}

In Algorithm~\ref{alg:aic}, each AIC reads the block offsets of the current window from \texttt{rw\_ptr}, intersects the resulting range with its assigned interval, and skips the window if the intersection is empty (Lines~1--5). The core then allocates a $16\times N$ accumulator in L0C (Line~6) and groups its contiguous blocks in storage order. Each group contains at most $G$ blocks (\texttt{groupR}), and the last group may contain fewer (Lines~7--8).

Duet-BCSR stores the blocks of a window contiguously, so CopyInA transfers all blocks of $A$ in the group from GM to L1 with one DataCopy (Line~9). CopyInB uses the column indices in \texttt{blk\_col\_ref} to gather the corresponding rows of $B$ into L1 (Line~10). SplitA loads the group into L0A with one LoadData, while SplitB loads the corresponding data from $B$ into L0B with a single transposing load (Lines~11--12).

Each group requires one Mmad instruction, with a reduction dimension of $16G$ for a full group. The first product initializes the accumulator, and subsequent products accumulate into it (Line~13). After the last group in the window, FixPipe writes the accumulated result to GM in one transfer, and the core releases the accumulator (Lines~15--16). The MTE2, MTE1, and M queues handle transfers to L1, loads into L0, and matrix multiplication, respectively. This pipeline overlaps computation on the current group with data transfers for subsequent groups.

Each block of $A$ requires 16 rows of $B$, each containing $N$ elements. With FP16 inputs, each element occupies 2~B, and double buffering reserves space for two groups. With 64~KB of L0B, the group size is limited to 8 blocks ($2\times 8\times 16\times 128\times 2\,\mathrm{B}=65{,}536\,\mathrm{B}$) at $N=128$ and 4 blocks ($2\times 4\times 16\times 256\times 2\,\mathrm{B}=65{,}536\,\mathrm{B}$) at $N=256$.

When the last block of a window requires zero padding after column condensation, CopyInB still fetches a row of $B$ for each padded column. As Figure~\ref{fig:aic-kernel}(b) shows, reusing the last valid column index can cause multiple AICs to read the same row of $B$ in quick succession, increasing contention for shared memory resources. With spread padding, we set each padding index to $i\bmod K$ during preprocessing, where $i$ is the zero-based position in \texttt{blk\_col\_ref} and $K$ is the original column count of $A$. This spreads MTE2 read requests across rows of $B$. Because the padded columns of $A$ contain only zeros, the result is unchanged as long as all entries of $B$ are finite.

For matrices with short rows, windows may contain too few blocks to fill a transfer group. We implement two optional schemes for such cases. The interleaved layout in Figures~\ref{fig:formats}(d) and~\ref{fig:aic-kernel}(a) stores blocks of adjacent windows at alternating even and odd positions so that both windows share one contiguous DataCopy and one group loop. Two strided LoadData instructions separate the A blocks for independent accumulation. PAIR scheduling keeps the two windows separate in memory and alternates their block pointers within a core, overlapping the writeback of one window with transfers and computation for the other. During preprocessing, we choose among single-window execution and these two schemes based on the window count and the mean number of blocks per window.

\begin{algorithm}[t]
\caption{AIC kernel with grouped block transfers}
\label{alg:aic}
\fontsize{8.5}{10.8}\selectfont\raggedright
\setlength{\parskip}{0pt}
\setlength{\parindent}{0pt}
\newcommand{\kstep}[3]{\noindent\makebox[1.5em][r]{\scriptsize #1:}\hspace{.55em}\hspace*{#2em}#3\par}
\textbf{Input:} Duet-BCSR $A$, $B$, group size $G$, windows $W_c$,\\
\hspace*{3.2em}block range $I_c$ of core $c$\par
\textbf{Output:} Updated row windows of $C$\par
\smallskip
\kstep{1}{0.0}{\textbf{for} $w \in W_c$ \textbf{do}}
\kstep{2}{1.35}{$J \gets [\mathrm{rw\_ptr}[w],\,\mathrm{rw\_ptr}[w+1])$}
\kstep{3}{1.35}{$I \gets J \cap I_c$}
\kstep{4}{1.35}{\textbf{if} $I=\varnothing$ \textbf{then continue}}
\kstep{5}{1.35}{$[s,e) \gets I$}
\kstep{6}{1.35}{$T \gets \mathrm{AllocL0C}(16,N)$}
\kstep{7}{1.35}{\textbf{for} $i \gets s$ \textbf{to} $e-1$ \textbf{step} $G$ \textbf{do}}
\kstep{8}{2.7}{$g \gets [i,\min(i+G,e))$}
\kstep{9}{2.7}{$A_1 \gets \mathrm{CopyInA}(\mathrm{blk\_values}[g])$}
\kstep{10}{2.7}{$B_1 \gets \mathrm{CopyInB}(B,\mathrm{blk\_col\_ref}[g])$}
\kstep{11}{2.7}{$A_0 \gets \mathrm{SplitA}(A_1)$}
\kstep{12}{2.7}{$B_0 \gets \mathrm{SplitB}(B_1)$}
\kstep{13}{2.7}{$\mathrm{Mmad}(T,A_0,B_0,\mathrm{init}=(i=s))$}
\kstep{14}{1.35}{\textbf{end for}}
\kstep{15}{1.35}{$\mathrm{FixPipe}(C_w,T,\mathrm{atomic}=(I\ne J))$}
\kstep{16}{1.35}{$\mathrm{Free}(T)$}
\kstep{17}{0.0}{\textbf{end for}}
\vspace{2pt}\end{algorithm}

\begin{table*}[!t]
\caption{Matrix sizes and row imbalance by dataset.}\label{tab:datasets}
\centering
\small
\setlength{\tabcolsep}{2pt}
\begin{tabular*}{\linewidth}{@{\extracolsep{\fill}}lrrrrrr@{}}
\toprule
Dataset & Count & Rows (median) & Rows (max) & NNZ (median) & NNZ (max) & Row imbalance \\
\midrule
Bai & 72 & 891 & 23,560 & 4,660.50 & 484,256 & 0.11 \\
Gset & 33 & 2,000 & 10,000 & 14,000 & 41,459 & 0.16 \\
HB & 179 & 685 & 15,439 & 3,600 & 543,162 & 0.45 \\
VDOL & 91 & 2,513 & 18,476 & 14,902 & 117,580 & 2.01 \\
JGD\_Homology & 113 & 1,365 & 141,120 & 6,300 & 705,600 & 0.00 \\
Pajek & 98 & 13,332 & 240,547 & 3,129 & 560,943 & 6.77 \\
BigData & 50 & 133,851.50 & 3,538,495 & 883,129 & 123,718,152 & 1.70 \\
\bottomrule
\end{tabular*}
\end{table*}

\subsubsection{AIV Kernel}

In Algorithm~\ref{alg:aiv}, each AIV uses a ring buffer in the UB to stage rows of $B$, starting with the first slot (Line~1). For each window, the core reads the first and last of the 17 WCSR row pointers to identify the window's nonzero range. It intersects this range with its assigned interval and skips the window if the intersection is empty (Lines~2--6).

The core clears a $16\times N$ FP32 accumulator in the UB (Line~7). It then reads two consecutive row pointers for each row and visits only the nonzeros assigned to it within that row (Lines~8--10). Only the first and last windows assigned to the core may require adjustments to the row boundaries. The column indices and nonzero values of each row occupy separate contiguous regions in GM, facilitating prefetching.

For each nonzero, MTE2 uses its column index to fetch the corresponding row of $B$ into the current slot (Line~11). Axpy scales the fetched row by the nonzero value and adds it to the corresponding row of the accumulator (Line~12). The core then advances to the next slot, wrapping around after the last slot (Line~13). The partial sums for all rows remain in the UB until the core finishes its work on the window, allowing it to write the entire result back to GM in one transfer (Line~16).

\begin{algorithm}[t]
\caption{AIV kernel with window accumulation}
\label{alg:aiv}
\fontsize{8.5}{10.8}\selectfont\raggedright
\setlength{\parskip}{0pt}
\setlength{\parindent}{0pt}
\newcommand{\kstep}[3]{\noindent\makebox[1.5em][r]{\scriptsize #1:}\hspace{.55em}\hspace*{#2em}#3\par}
\textbf{Input:} WCSR $A$, $B$, ring depth $S$, windows $W_c$,\\
\hspace*{3.2em}nonzero range $I_c$ of core $c$\par
\textbf{Output:} Updated row windows of $C$\par
\smallskip
\kstep{1}{0.0}{$q \gets 0$}
\kstep{2}{0.0}{\textbf{for} $w \in W_c$ \textbf{do}}
\kstep{3}{1.35}{$p \gets 17w$}
\kstep{4}{1.35}{$J \gets [\mathrm{row\_ptr}[p],\,\mathrm{row\_ptr}[p+16])$}
\kstep{5}{1.35}{$I \gets J \cap I_c$}
\kstep{6}{1.35}{\textbf{if} $I=\varnothing$ \textbf{then continue}}
\kstep{7}{1.35}{$\mathrm{Duplicate}(T,0,16N)$}
\kstep{8}{1.35}{\textbf{for} $r \gets 0$ \textbf{to} $15$ \textbf{do}}
\kstep{9}{2.7}{$R \gets [\mathrm{row\_ptr}[p+r],\,\mathrm{row\_ptr}[p+r+1])$}
\kstep{10}{2.7}{\textbf{for} $t \in R \cap I$ \textbf{do}}
\kstep{11}{4.05}{$\mathrm{DataCopy}(\mathrm{slot}[q],B[\mathrm{col}[t],\,{:}])$}
\kstep{12}{4.05}{$\mathrm{Axpy}(T[r,\,{:}],\mathrm{slot}[q],\mathrm{val}[t])$}
\kstep{13}{4.05}{$q \gets (q+1)\bmod S$}
\kstep{14}{2.7}{\textbf{end for}}
\kstep{15}{1.35}{\textbf{end for}}
\kstep{16}{1.35}{$\mathrm{Store}(C_w,T,\mathrm{atomic}=(I\ne J))$}
\kstep{17}{0.0}{\textbf{end for}}
\vspace{2pt}\end{algorithm}

\section{Experiments}\label{sec:4}

\subsection{Experimental Setup}\label{sec:4.1}

We evaluate Duet-SpMM on the Atlas 800I A2 with FP16 inputs and $N=128$ for NPU kernel comparisons. Our 636 matrices from SuiteSparse~\cite{ref31}, SNAP~\cite{ref42}, and OGB~\cite{ref35} cover computational fluid dynamics, graph theory, social network analysis, and graph machine learning. We group the matrices into seven families (Table~\ref{tab:datasets}): Bai, Gset, HB, VDOL, \texttt{JGD\_Homology}, Pajek, and BigData. BigData comprises 50 large matrices from diverse applications. We report the median row-length coefficient of variation for each dataset. For each matrix, we divide the population standard deviation of row lengths by their mean, including empty rows.

We compare four NPU baselines. Moustafa~\cite{ref06} is an AIC-only method that densifies sparse blocks at runtime for blocked matrix multiplication. AscSpMM~\cite{ref10} uses Vector-CSR and pipelines dense operand gathering and rearrangement on AIVs with matrix multiplication on AICs. NeutronSparse~\cite{ref07} and Ascend-SpMM~\cite{ref09} assign different matrix regions to AICs and AIVs for concurrent SpMM. We reimplemented Moustafa from the paper and NeutronSparse from the paper and its public Lite version. For AscSpMM, we use the authors’ implementation and report the median kernel time over 20 runs after one warm-up run. We compare this median with a single measured kernel time for Duet-SpMM. On the A100 PCIe GPU, we evaluate NVIDIA cuSPARSE~\cite{ref36}, DTC-SpMM~\cite{ref14}, HC-SpMM~\cite{ref17}, and TileSpMM~\cite{ref22}. Our end-to-end baselines are the native GCN implementations in MindSpore-GL~\cite{ref37} and PyG~\cite{ref38}. Table~\ref{tab:hardware} lists both platforms.

\begin{table}[!tbp]
\caption{Hardware specifications per accelerator.}\label{tab:hardware}
\centering
\footnotesize
\setlength{\tabcolsep}{2pt}
\begin{tabular*}{\linewidth}{@{\extracolsep{\fill}}lcc@{}}
\toprule
Specification & Atlas 800I A2 & A100 PCIe 40 GB \\
\midrule
Compute units & 24 AICs + 48 AIVs & 108 SMs \\
Memory & 64 GB & 40 GB \\
Dense FP16 peak & 280 TFLOPS & 312 TFLOPS \\
Memory bandwidth & 1,600 GB/s & 1,555 GB/s \\
Power & 350 W & 250 W \\
\bottomrule
\end{tabular*}
\end{table}

For mode selection, we set the AIC-only runtime threshold $T_{\mathrm{min}}$ to 35 $\mu$s and the minimum predicted time savings $H$ to 9.4 $\mu$s. For adaptive reordering, we set the adjacent-row overlap threshold $\tau$ to 0.6 and the minimum reduction in block count for minsort $\eta$ to 5\%. We draw up to $T=1024$ samples and set the similarity threshold $\theta$ to 0.2 and the threshold $\rho$ for the fraction of similar pairs to 0.5\%. LSH-Groot uses MinHash signatures of dimension $P=128$. The banding configuration $(b,r)$ starts at $(28,2)$ and advances to $(42,3)$ and then $(32,4)$ as needed. For FP16 inputs at $N=128$, we express costs in microseconds and set $(a_{\mathrm{blk}},a_{\mathrm{win}},a_{\mathrm{emp}})=(0.254,0.390,0.320)$ and $(v_{\mathrm{nnz}},v_{\mathrm{win}})=(0.0174,0.862)$. The fixed AIC costs are 2.08 in AIC-only mode and 7.25 in MIX mode. For small workloads, we include an additional fixed AIV cost of 6.0.

\subsection{SpMM Kernel Performance on NPUs}\label{sec:4.2}

\begin{figure}[!t]
\centering
\includegraphics[width=\linewidth]{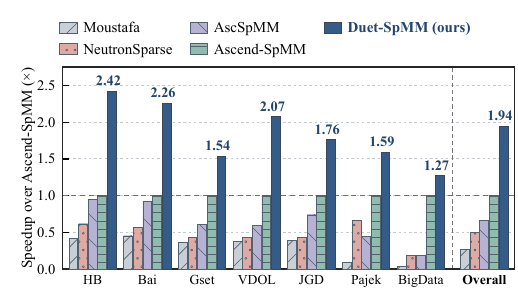}
\caption{Geometric mean speedups relative to Ascend-SpMM on the 626 matrices timed by all five methods, including 40 from BigData.}
\Description{Grouped bars compare Moustafa, NeutronSparse, AscSpMM, Ascend-SpMM and Duet-SpMM. Duet-SpMM has the highest geometric mean speedup in each family.}
\label{fig:npu-speedup}
\end{figure}

Figure~\ref{fig:npu-speedup} compares the five methods on the 626 matrices for which all five produced timings. For each baseline, we also report the geometric mean speedup over all matrices with timings for both that baseline and Duet-SpMM. Across 636 matrices, Duet-SpMM achieves $3.91\times$ over NeutronSparse and $1.93\times$ over Ascend-SpMM. Duet-SpMM outperforms the state-of-the-art Ascend-SpMM on 582 matrices (91.51\%). It achieves $7.12\times$ on the 626 matrices timed by Moustafa. AscSpMM ran out of device memory on \texttt{ogbl-wikikg2}, leaving 635 comparable matrices.

The advantage over Moustafa widens on BigData, where Duet-SpMM achieves a geometric mean speedup of \textcolor{black}{32.21}$\times$ across the 40 comparable matrices. When rows in a window share few active columns, some blocks remain sparsely populated even after column condensation. Moustafa densifies these blocks for execution on AICs, so padding zeros also participate in matrix multiplication. In MIX mode, Duet-SpMM uses its cost model to assign different row windows to AICs and AIVs for concurrent execution, easing the throughput bottleneck of relying solely on AICs. Specifically, AICs process windows suited to blocked computation in Duet-BCSR format, while AIVs process the remaining windows one nonzero at a time in WCSR format. This division reduces redundant computation on poorly filled blocks.
Duet-SpMM outperforms AscSpMM on all 635 comparable matrices, with a geometric mean speedup of $2.99\times$ overall and $7.07\times$ on the 49 comparable BigData matrices. AscSpMM overlaps irregular operand accesses on AIVs with matrix multiplication on AICs, but AICs still perform most multiply-adds. With uneven sparsity, both preparation and computation costs can vary substantially across windows. Duet-SpMM lets AIVs execute SpMM independently on their assigned windows. By balancing work across engines and among cores within each engine, Duet-SpMM improves the efficiency of parallel execution on both engines.

Across all 50 BigData matrices, Duet-SpMM achieves geometric mean speedups of \textcolor{black}{6.88}$\times$ and \textcolor{black}{1.24}$\times$ over NeutronSparse and Ascend-SpMM, respectively, both of which also support dual-engine execution. A distinguishing feature of our cost model is that it explicitly accounts for the fixed cost of processing each row window in addition to the number of blocks or nonzeros. We use these estimates first to migrate row windows greedily between engines and then to distribute work evenly among physical cores within each engine, reducing imbalance at both levels.

\subsection{Cost and Effectiveness of Adaptive Reordering}\label{sec:4.3}

\begin{figure}[!htbp]
\centering
\includegraphics[width=\linewidth]{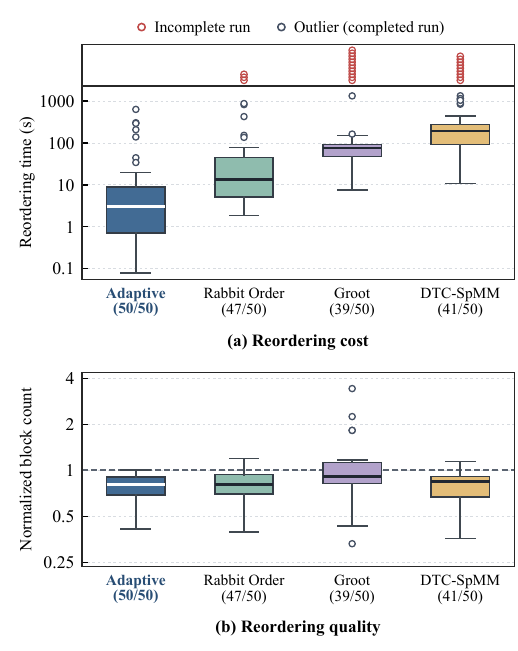}
\caption{Reordering on BigData. Panel (a) shows elapsed time in seconds. Panel (b) shows the block count relative to that of the original row order. Boxes show the interquartile range and horizontal lines mark medians. Dark circles indicate outliers among completed runs. Each red circle above panel (a) denotes one incomplete run.}
\Description{The panels compare adaptive reordering, Rabbit Order, Groot, and DTC-SpMM on 50, 47, 39, and 41 matrices, respectively.}
\label{fig:reorder-cost}
\end{figure}

\begin{figure*}[!tp]
\centering
\includegraphics[width=\textwidth]{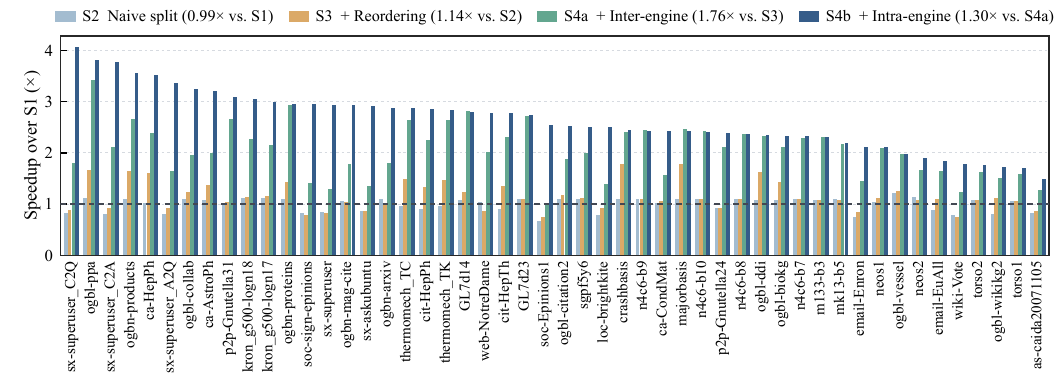}
\caption{Per-matrix speedups over S1 on BigData, sorted by decreasing speedup of S4b over S1. The legend reports the geometric mean speedup of each stage over the preceding stage.}
\Description{The four configurations S2, S3, S4a, and S4b are compared against S1 across 50 matrices.}
\label{fig:ablation}
\end{figure*}

We compare adaptive reordering, Rabbit Order~\cite{ref08}, Groot~\cite{ref29}, and DTC-SpMM~\cite{ref14} on BigData. Under the same time and memory limits, only adaptive reordering completes all 50 matrices. Rabbit Order, Groot, and DTC-SpMM complete 47, 39, and 41, respectively. We exclude timeouts and out-of-memory failures without imputing runtimes and compute geometric means of per-matrix ratios on each pair’s common subset.

Figure~\ref{fig:reorder-cost}(a) shows reordering time and Figure~\ref{fig:reorder-cost}(b) shows block counts relative to the original order. Compared with Rabbit Order, Groot, and DTC-SpMM, our adaptive strategy reduces reordering time by 84.22\%, 97.43\%, and 98.87\%, respectively. We measure the workload after column condensation by the number of blocks produced. With adaptive reordering, this workload is 1.85\% lower than with Rabbit Order, 13.88\% lower than with Groot, and 0.85\% higher than with DTC-SpMM’s two-level row reordering. Selecting minsort for 36 of 50 matrices avoids many similarity searches, although some matrices retain more blocks. Assessing reordering potential thus keeps preprocessing costs low while preserving competitive reordering quality.

\subsection{Ablation of Two-Level Partitioning and Reordering}\label{sec:4.4}

We evaluate five successive configurations on BigData50. S1 retains the original row order and uses only AICs. S2 divides nonzeros between engines in proportion to their throughput and distributes work evenly among AICs by block count and among AIVs by nonzero count. S3 adds adaptive reordering. S4a replaces the inter-engine assignment policy with cost-based window migration. S4b implements the full split-aware hierarchical partitioning by charging each core for every window segment it processes. To isolate the effects of these changes from those of interleaving (ILV) and mode selection, we use PAIR scheduling throughout and force MIX mode from S2 through S4b.

Figure~\ref{fig:ablation} reports speedups over S1 for each configuration. S2 achieves a geometric mean speedup of 0.99$\times$ over S1, indicating that a simple throughput-based split slightly reduces performance overall. Adding adaptive reordering brings S3 to 1.14$\times$ over S2. Cost-based partitioning across engines delivers the largest gain, with S4a achieving 1.76$\times$ over S3 and accelerating all 50 matrices. Even with engine assignments fixed, S4b delivers a further 1.30$\times$ over S4a, improving performance on 46 matrices. Both levels of partitioning contribute to the cumulative speedup of 2.57$\times$ for S4b over S1. Assigning work to both engines alone is therefore insufficient. By accounting for sparse storage formats and their execution paths at both levels of partitioning, Duet-SpMM exploits more of the parallelism available across the two engines.

\begin{figure}[!b]
\centering
\includegraphics[width=\linewidth]{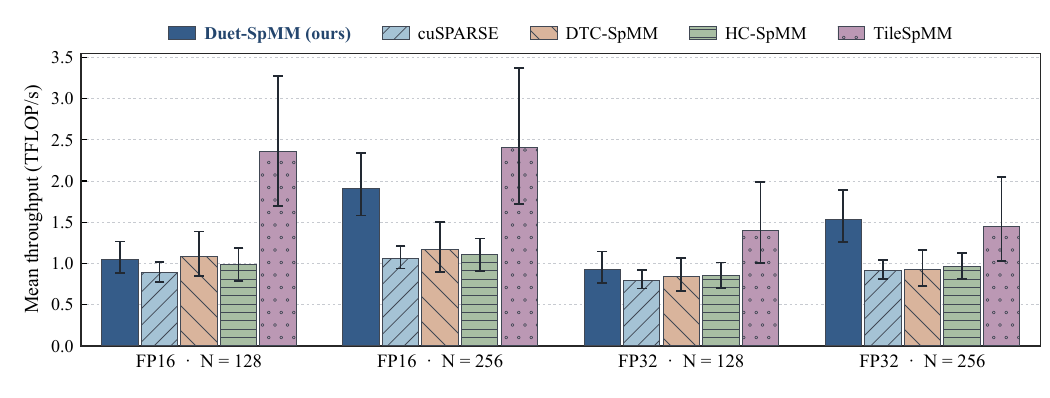}
\caption{\textcolor{black}{Mean throughput of Duet-SpMM on the Atlas 800I A2 and four GPU implementations on the A100. Error bars show 95\% bootstrap confidence intervals over matrices.}}
\Description{TileSpMM has the highest mean throughput in three configurations. Duet-SpMM has the highest mean throughput for FP32 inputs at N equal to 256.}
\label{fig:cross-platform}
\end{figure}

\begin{figure*}[!tp]
\centering
\includegraphics[width=\textwidth]{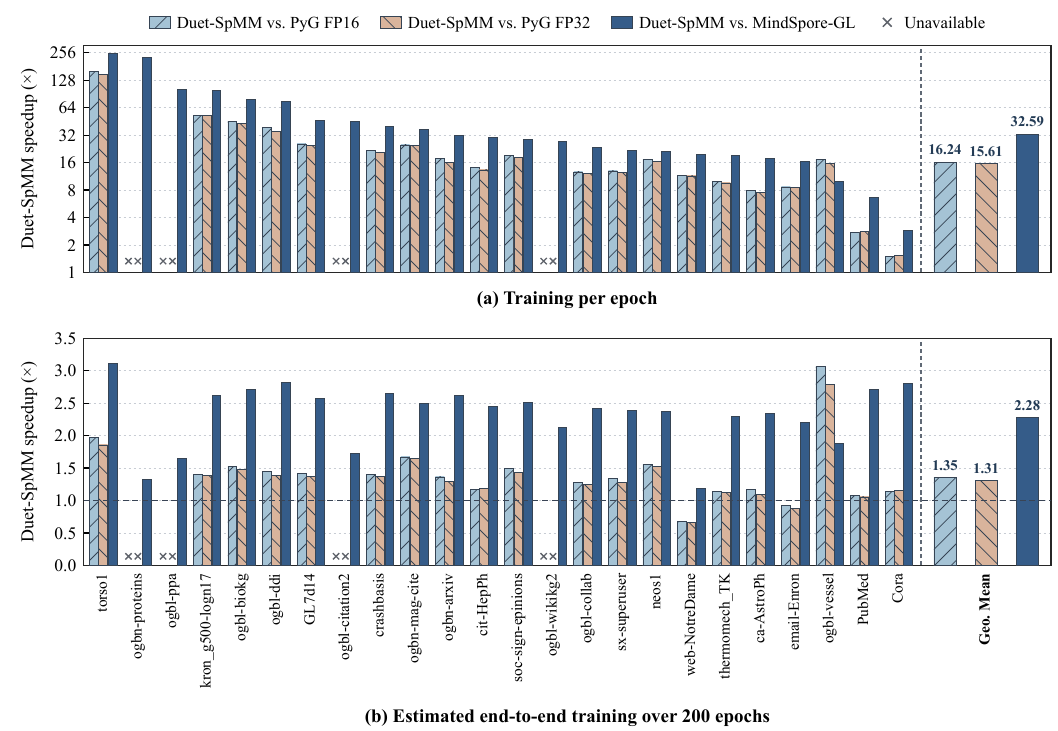}
\caption{GCN training speedups of Duet-SpMM on individual graphs. (a) Speedups based on measured per-epoch times. (b) Speedups based on estimated total times for 200 epochs, including one-time costs. Crosses indicate unavailable results.}
\Description{Paired comparisons against PyG FP16, PyG FP32, and MindSpore-GL on 20, 20, and 24 graphs, respectively. Crosses indicate unavailable results.}
\label{fig:gcn-training}
\end{figure*}

\subsection{Cross-Platform Comparison with GPU Implementations}\label{sec:4.5}

{\color{black}
We vary the feature dimension $N$ from 128 to 256 for FP16 and FP32 inputs on the 46 BigData matrices whose dimensions and nonzero counts match across platforms. TileSpMM uses TF32 arithmetic for FP32 inputs. Figure~\ref{fig:cross-platform} reports arithmetic mean throughput. We also report the geometric mean of per-matrix speedups, computed by dividing each GPU implementation's execution time by that of Duet-SpMM.

Duet-SpMM widens its lead over cuSPARSE, DTC-SpMM, and HC-SpMM as $N$ increases. For FP16 inputs, its geometric mean speedups over these methods rise from $1.15\times$, $1.07\times$, and $1.41\times$ to $1.70\times$, $1.78\times$, and $2.03\times$, respectively. For FP32 inputs at $N=256$, the corresponding speedups reach $1.55\times$, $1.76\times$, and $1.69\times$.

Duet-SpMM still trails TileSpMM, a state-of-the-art GPU implementation, by a substantial margin at $N=128$. Its mean throughput reaches only 44.46\% and 66.06\% of TileSpMM's for FP16 and FP32 inputs, respectively. At $N=256$, this fraction rises to 79.07\% for FP16. For FP32, the two methods achieve comparable mean throughput (1.53 versus 1.44~TFLOP/s), with Duet-SpMM running faster on 34 of the 46 matrices.

Doubling $N$ increases the mean throughput of Duet-SpMM by 82.09\% for FP16 and 65.04\% for FP32, whereas the gains for the four GPU implementations range from 2.39\% to 20.00\%. One possible explanation is that the NPU has unused memory bandwidth at smaller feature dimensions. The column indices of the sparse matrix $A$ can direct consecutive accesses to distant rows of the dense matrix $B$, but features within each row are contiguous. A larger $N$ lets both AICs and AIVs transfer more contiguous data per indexed row access, potentially improving effective bandwidth while amortizing address calculation and instruction dispatch.
}

\subsection{End-to-End GCN Training}\label{sec:4.6}

We select 24 graphs from our dataset to examine how much of the SpMM speedup translates into faster GNN training. We use a two-layer GCN~\cite{ref39} with a hidden dimension of 128. After adding self-loops, we symmetrically normalize the adjacency matrix to obtain $\hat A=D^{-1/2}(A+I)D^{-1/2}$, where $D$ is the degree matrix after adding self-loops. Because all epochs on a given graph share the same adjacency matrix, Duet-SpMM performs reordering, partitioning, and format conversion just once before training. We first compare the time per epoch, including the forward pass, backward pass, and parameter update. We then estimate the total runtime for 200 epochs from the measured per-epoch times, accounting for process overhead for each method and the one-time preprocessing cost of Duet-SpMM.

Figure~\ref{fig:gcn-training}(a) shows per-epoch speedups. For each baseline, we compute per-graph speedups on graphs for which both the baseline and Duet-SpMM yield results. Duet-SpMM achieves a geometric mean per-epoch speedup of 15.61$\times$ over PyG FP32 across the 20 comparable graphs. Against MindSpore-GL, the speedup is 32.59$\times$ across all 24 graphs.

As shown in Figure~\ref{fig:gcn-training}(b), after including one-time costs, the estimated end-to-end geometric mean speedups over 200 epochs are 1.31$\times$ and 2.28$\times$ over PyG FP32 and MindSpore-GL, respectively. On torso1, for example, Duet-SpMM achieves a per-epoch speedup of 249.94$\times$ over MindSpore-GL. Accounting for one-time costs brings the end-to-end speedup over 200 epochs to 3.11$\times$.

On large graphs, intermediate data generated during neighborhood aggregation can substantially affect training costs. Consider a message-passing implementation in PyG or MindSpore-GL that first generates a message for each edge and then aggregates messages by destination node. At a fixed feature dimension, the storage required for these messages grows linearly with the number of edges and can exceed available device memory. Duet-SpMM aggregates features directly within the kernel, avoiding the cost of writing all edge messages to device memory and reading them back.

Because Duet-SpMM reuses the same preprocessing results across epochs, the amortized cost per epoch falls as training proceeds. For small graphs or short training runs, however, the savings per epoch may be insufficient to offset preprocessing. On web-NotreDame, for example, Duet-SpMM achieves a 19.92$\times$ per-epoch speedup over MindSpore-GL, but preprocessing takes 64.78 seconds, limiting the end-to-end speedup over 200 epochs to 1.19$\times$.

\section{Related Work}\label{sec:5}

\subsection{SpMM on Conventional Parallel Platforms}\label{sec:5.1}

SpMM is a classic operation in sparse linear algebra, and its optimization on conventional parallel platforms has attracted sustained interest. Alongside widely used GPU libraries such as cuSPARSE~\cite{ref36}, researchers have developed kernels for specific applications. GE-SpMM~\cite{ref11} optimizes feature access and workload distribution for sparse aggregation in GNNs, while Sputnik~\cite{ref12} handles irregular sparsity through fine-grained tiling and aligned memory accesses. For large-scale parallel systems, Acer et al.~\cite{ref40} incorporate multiple measures of communication volume into an SpMM partitioning model to reduce data exchange between nodes.

On heterogeneous and custom accelerators, task assignment also depends on the capabilities of the processing units. HotTiles~\cite{ref28} uses analytical modeling to map matrix regions of different densities to the processing units best suited to them. SPADE~\cite{ref41} addresses data movement in SpMM and SDDMM through hardware design, exposing a tile-level instruction interface and tightly coupling accelerator processing units to the CPU memory system.

\subsection{SpMM on GPU Matrix Engines and Heterogeneous Cores}\label{sec:5.2}

GPU Tensor Cores efficiently execute regular matrix multiplications, but tiling a sparse matrix directly into fixed-size blocks often introduces substantial zero padding. TC-GNN~\cite{ref13} uses SGT to condense nonempty columns within each row window, reducing the number of blocks processed. To improve the efficiency of computation on these blocks, DTC-SpMM~\cite{ref14}, SMaT~\cite{ref15}, and Acc-SpMM~\cite{ref16} explore sparse data layouts, reordering, task mapping, and kernel pipelining.

Even after column condensation, block fill ratios can vary substantially across regions of the same matrix. FlashSparse~\cite{ref21} uses fine-grained vector blocks to reduce padding and redundant computation. TileSpMM~\cite{ref22} varies tile sizes to balance the cost of padding in sparse regions against the benefits of data reuse in denser regions. To overlap data movement with matrix computation, Voltrix~\cite{ref23} combines asynchronous transfers with load-balanced scheduling, while AsyncSparse~\cite{ref24} builds a pipeline using the GPU’s Tensor Memory Accelerator (TMA), asynchronous matrix instructions, and warp specialization.

For regions with low block fill ratios, processing individual nonzeros directly on CUDA Cores can be more efficient. HC-SpMM~\cite{ref17} exploits the complementary strengths of CUDA Cores and Tensor Cores by selecting an execution path based on matrix structure. HR-SpMM~\cite{ref18} and RSH-SpMM~\cite{ref19} combine partitioning based on row structure with hybrid kernels, while Libra~\cite{ref20} considers both data locality and compute unit utilization when distributing work. AICs and AIVs on Ascend NPUs offer similar computational trade-offs. They are physically independent, however, with separate on-chip buffers and explicit data transfer paths. Estimating the cost of a given task on each engine therefore requires accounting for how the two paths organize and move data.

\subsection{SpMM on Ascend NPUs}\label{sec:5.3}

In an early SpMM implementation for the Ascend AI Core, Moustafa~\cite{ref06} used multilevel tiling, runtime densification, and core scheduling to execute blocked matrix multiplication on Cube units. As AICs and AIVs gained the ability to execute tasks independently, subsequent work explored several ways to coordinate them. AscSpMM~\cite{ref10}, for example, divides operand preparation and matrix multiplication for the same task between the two engines. It organizes operands in Vector-CSR format. Vector cores decode indices and gather and arrange the corresponding rows of B, while Cube cores perform matrix multiplication. A two-slot circular buffer allows these stages to overlap.

Another approach partitions the sparse matrix so that AICs and AIVs each perform SpMM on their assigned portions. Parallel efficiency then depends directly on how closely the engines’ completion times match. NeutronSparse~\cite{ref07} improves locality through global and local reordering and tile reuse. It determines an initial partition using a cost model based on arithmetic work and measured effective throughput, then dynamically migrates tasks using feedback from previous iterations. Ascend-SpMM~\cite{ref09} models the cost of accessing the dense matrix B. It estimates the memory traffic of the two paths from the numbers of nonempty column segments and nonzeros in a row window and predicts execution time using effective memory bandwidth. These predictions guide a density-aware mapping that bounds conflicts. At runtime, Ascend-SpMM uses a hierarchy-aware pipeline on AICs and implicit synchronization through a circular buffer on AIVs.

Duet-SpMM also divides work by task and incorporates each engine’s storage format and execution granularity into its cost model. Two tasks with the same number of blocks or nonzeros can incur different fixed costs if one spans more row windows. We therefore count blocks in Duet-BCSR and nonzeros in WCSR and explicitly account for the window overhead of each path. To assign a window to an engine, we compare its predicted execution times on AICs and AIVs. Within each engine, we express the fixed cost of the window segments handled by each core in equivalent blocks or nonzeros and use these costs to determine each physical core’s task range.

\subsection{Reordering and Preprocessing Costs}\label{sec:5.4}

Reordering improves data locality by grouping related rows or vertices. Rabbit Order~\cite{ref08} uses a fast graph reordering algorithm based on community structure. Jiang et al.~\cite{ref56} use locality-sensitive hashing (LSH) to accelerate hierarchical clustering of similar rows for SpMM and SDDMM. Groot~\cite{ref29} uses a row similarity graph and a tree to place rows that share many active columns in the same window, improving block fill ratios. Finding similar rows, however, takes time. When a sparse matrix is reused, the savings per invocation and the number of invocations together determine whether reordering pays off. Mehrabi et al.~\cite{ref57} use matrix and hardware features to predict which row permutation to apply. Merkel et al.~\cite{ref30} systematically study the effectiveness and selection of reordering strategies and the amortization of preprocessing costs in GNN training.

Because the benefits of reordering vary widely across matrices, Duet-SpMM first uses the overlap in active columns between adjacent rows to decide whether to retain the original order. It then assesses lightweight minsort reordering by the reduction in block count after SGT~\cite{ref13}. We apply LSH-Groot only when minsort offers limited gains and sampling indicates that many similar rows remain. In this case, we extend Groot with MinHash~\cite{ref34} signatures and LSH~\cite{ref33} to filter candidate pairs and reduce the cost of exact row similarity computations.

\section{Conclusion}\label{sec:6}

Duet-SpMM co-designs sparse storage formats and two-level workload partitioning to match the execution paths of Ascend’s matrix and vector engines. To accommodate the different computational granularities and data transfer paths of AICs and AIVs, we organize sparse data in Duet-BCSR and WCSR, respectively. We use these formats and their corresponding execution paths to build a cost model that explicitly accounts for the costs of processing matrix blocks, individual nonzeros, and row windows. The model guides split-aware hierarchical partitioning. We first assign row windows to engines and then divide work among cores by block or by nonzero, accounting for the overhead of each window segment. Because the benefits of reordering vary substantially across matrices, we also design a three-stage adaptive strategy that uses the original sparsity pattern and the outcome of lightweight reordering to choose among retaining the original order, applying minsort, and running LSH-Groot.

On the Atlas 800I A2, Duet-SpMM achieves geometric mean speedups of $3.91\times$, $2.99\times$, and $1.93\times$ over NeutronSparse, AscSpMM, and Ascend-SpMM, respectively, on the comparable matrices in our 636-matrix dataset. On BigData, our adaptive strategy reduces reordering time by 97.43\% and the workload after column condensation by 13.88\% compared with Groot.

Duet-SpMM currently estimates the cost of each row window primarily from the structure of the sparse matrix. Even windows with similar block and nonzero counts can exhibit different degrees of locality when accessing the dense matrix B. In future work, we plan to study data reuse and memory contention when multiple physical cores access B concurrently and incorporate their effects on transfer time into the cost model to improve workload partitioning.

\begin{acks}
This work was supported by the CAAI-CANN Open Fund (Grant No.~CAAIXSJLJJ2025CANN05), the Open Research Fund of Pengcheng Laboratory (Grant No.~2025KF1A0020), and the Fundamental Research Funds for the Central Universities. The Harbin Institute of Technology Kunpeng\&Ascend Center of Cultivation provided partial support. We developed Duet-SpMM on the OpenI Community platform.
\end{acks}
\section*{Use of Generative AI}
We used Kimi K3, Gemini Neon, and GPT-6.3 Astra primarily to improve the code and polish the manuscript. These tools also assisted with translation and figure preparation. The authors manually reviewed the work for accuracy and verifiability. The first author takes full responsibility for the use of these tools. Each author takes full responsibility for the content of this paper.

\end{document}